 \documentclass[smallabstract,smallcaptions]{dccpaper}

\usepackage{epsfig}
\usepackage{amsmath}
\usepackage{amssymb}
\usepackage{color}
\usepackage{url}
\usepackage{booktabs,graphicx,amssymb,adjustbox,array}
\usepackage{hyperref}

\usepackage[font=footnotesize,skip=2pt]{caption}
\usepackage{enumitem}
\setlist{nosep}
\newlength{\figurewidth}
\newlength{\smallfigurewidth}

\usepackage{tikz}
\usepackage{eso-pic}

\begin{document}
\AddToShipoutPictureBG{
  \begin{tikzpicture}[remember picture,overlay]
    \node[
      anchor=north,
      font=\scriptsize\sffamily, 
      text=black,
      text opacity=0.65,
      align=center
    ] at ([yshift=-0.8cm]current page.north) {%
      ACCEPTED AS A POSTER AT THE 2027 DATA COMPRESSION CONFERENCE (DCC) \quad|\quad \copyright\ 2027 IEEE. PERSONAL USE PERMITTED.%
    };
  \end{tikzpicture}%
}
\title
{\large
\textbf{Compression for Which Machine? On the Effects of Downstream Task-Models on Learned Compression}
}

\author{%
Alon Harell$^{\ast}$, Ivan V. Bajić$^{\dagger}$ \\[0.5em]
\thanks{All text in this manuscript was written by the authors directly. Claude Code (Sonnet 5.5 and Opus 5.5) assisted in writing some code for both the library and experiments. Claude also aided in literature review, proofreading and formatting. \textbf{All code, outputs of that code, and references produced by Claude have been verified by the authors as correct and relevant}.}
{\small\begin{minipage}{\linewidth}\begin{center}
\begin{tabular}{ccc}
\multicolumn{3}{c}{Simon Fraser University} \\ 
\multicolumn{3}{c}{Burnaby, BC,  V5A 1S6, Canada} \\
$^\ast$\url{aharell@sfu.ca} && $^\dagger$\url{ibajic@sfu.ca}
\end{tabular}
\end{center}\end{minipage}}
}

\maketitle

\thispagestyle{empty}

\begin{abstract}
Compression for machines (CfM) is an emerging field wherein decoded media is used for downstream analysis by an automated task-model. Today, a newly proposed CfM codec must choose between international standard testing conditions and open-ended evaluation. The former creates well benchmarked evaluation using reliable but often archaic task-models, while the latter allows state-of-the-art task-models at the expense of reproducibility and comparability. In this paper we introduce the CfM-Model-Zoo, a repository containing hundreds of CfM ready task-models for multiple computer vision tasks. Using the CfM-Model-Zoo we demonstrate the effects of task-model selection on optimization and evaluation of CfM codecs as well as compression for task-models unseen during training.
\end{abstract}

\Section{Introduction} \label{sec:intro}

In recent years, automated analysis models in the field of computer-vision (task-models) have grown leaps and bounds in both accuracy and complexity. This, in turn, has made it increasingly challenging to run them on computationally limited edge-devices. Alongside significant work to improve edge computational abilities and reduce model complexity, this has led to the emergence of \emph{compression for machines} (CfM), sometimes also known as coding for machines, feature coding, split-inference, or task-aware compression. In CfM for computer vision, like in traditional compression, images or videos are compressed in order to minimize bitrate. Unlike traditional compression which balances bitrate against reconstruction quality (objective or perceptual), CfM prioritizes the performance of one or more task-models. In general, compression for machines can be performed in the input domain or in the feature-domain. Pixel-domain codecs compress the image or video itself and simply optimize for task based criteria, whereas feature-domain codecs compress features (or tokens) produced by a portion of the task-model known as the backbone or frontend (or part of it), before passing them to the subsequent part of the task-model known as the backend or task-head for analysis. Commonly, CfM methods are based on learned compression \cite{balle2017end,he2022elic} which allows training a codec end-to-end based from data, making adaptation to a task-objective easy.

The main focus of the CfM community is on the design of efficient codecs with good rate-distortion (RD) or rate-accuracy (RA) performance for a specific set of tasks and models. Often, a CfM method will utilize one specific model per given task, and generally just a single task per codec instance (with a few notable exceptions such as\cite{multitask_preprocess_ICM, zheng2026learned}). Computer vision is a continuously evolving field in which newer, better performing task-models continue to emerge at a rapid rate. The breakneck pace at which CV models improve creates a difficult challenge for the CfM community: for which task-models should we build our codecs? Commonly, pixel-domain approaches are considered inherently agnostic to the aforementioned question as they produce inputs any task-model can ingest, whereas feature-domain approaches are sensitive to task-model selection but often outdo their pixel-domain counterparts in terms of compression performance. 

In practice, there are two widely utilized approaches in selecting task-models in the existing literature. The first approach, driven by the standardization community, is to select a handful of well established task-models and build common test conditions for evaluation of CfM codec RA performance on these models alone. For example, the upcoming feature-domain MPEG FCM\cite{mpeg_fcm_cttc} and pixel-domain MPEG-VCM\cite{mpeg_vcm_ctc} both utilize the CompressAI-Vision\cite{compressai_vision2025} platform, which itself uses well established older models such as Faster R-CNN\cite{ren2016faster} and Mask R-CNN\cite{he2017mask} for object detection and instance segmentation respectively, as well as YOLOv3\cite{Redmon2018_yolov3} based JDE\cite{wang_jde_2020} for multiple object tracking (MOT) and RTMO\cite{lu_rtmo_2024} for pose estimation. In standardization efforts, the evaluation datasets are also predetermined, and the two above use a combination of OpenImagesV6\cite{kuznetsova_openimages_2020, benenson2019large}, SFU-HW\cite{choi_sfuhw_2021}, TVD\cite{xu_tvd_2021}, and HiEve\cite{lin_hieve_2020} datasets. Although the standards based approach leads to a clear benchmark for comparing various codecs, its lack of flexibility greatly limits the practical applications and relevance of CfM codecs as the benchmark models are quickly superseded in their respective tasks. 

The alternative approach, perhaps even less optimal, is to leave the selection of the task-model (or models) up to each individual work. This approach allows CfM codecs to remain applicable in the more current landscape of task-models and thus more relevant to real life applications. Unfortunately, in the greater CfM community, the freedom in model choice has led to a wide range of task-models being used with little consistency across publications. To demonstrate this, Table~\ref{tbl:publications} contains a (non-exhaustive) survey of CfM publications and their corresponding tasks, models, and datasets. For example, \cite{pre_transform_icm} uses VGG 16\cite{vgg}; \cite{entropic_student} uses a ResNet-50\cite{resnet}, \cite{dubois2021lossy} uses a CLIP variant\cite{clip}; all evaluated for classification on the ImageNet\cite{imagenet2015} dataset. 

\begin{table*}[ht]
\centering
\scriptsize
\setlength{\tabcolsep}{2.2pt}
\renewcommand{\arraystretch}{0.95}
\caption{Task models and datasets used by papers following the MPEG compression-for-machines test conditions and by a representative selection of CfM publications.}
\label{tbl:publications}
\begin{adjustbox}{max width=\textwidth}
\begin{tabular}{>{\raggedright\arraybackslash}p{4.3cm}ccccccccccccccc@{}p{10pt}@{}ccccccccc}
 & \multicolumn{15}{c}{\textbf{Task models}} & & \multicolumn{9}{c}{\textbf{Datasets}} \\
\cmidrule(lr){2-16}\cmidrule(lr){18-26}
\textbf{Paper} & \rotatebox{90}{Faster R-CNN} & \rotatebox{90}{Mask R-CNN} & \rotatebox{90}{RetinaNet\cite{retinanet}} & \rotatebox{90}{YOLO} & \rotatebox{90}{JDE} & \rotatebox{90}{ByteTrack\cite{zhang_bytetrack_2022}} & \rotatebox{90}{DeepLab\cite{chen_deeplabv3_2017}} & \rotatebox{90}{Mask2Former} & \rotatebox{90}{ResNet} & \rotatebox{90}{VGG} & \rotatebox{90}{ViT/Swin} & \rotatebox{90}{ConvNeXt} & \rotatebox{90}{CLIP} & \rotatebox{90}{DINOv2} & \rotatebox{90}{Other} & & \rotatebox{90}{ImageNet} & \rotatebox{90}{COCO} & \rotatebox{90}{VOC\cite{everingham_voc_2010}} & \rotatebox{90}{OpenImages} & \rotatebox{90}{SFU-HW} & \rotatebox{90}{TVD} & \rotatebox{90}{HiEVE} & \rotatebox{90}{DAVIS\cite{pont_davis2017_2018}} & \rotatebox{90}{Other} \\
\midrule
Following MPEG VCM / FCM test conditions\cite{merlos2025feature,efficient_fcm_iscas2025} & \checkmark & \checkmark &  &  & \checkmark &  &  &  &  &  &  &  &  &  &  & &  &  &  & \checkmark & \checkmark & \checkmark & \checkmark &  &  \\
\midrule
LSMnet\cite{fischer2025boosting} & \checkmark & \checkmark &  &  &  &  &  &  &  &  &  &  &  &  & \checkmark & &  &  &  &  &  &  &  &  & \checkmark \\
RL-RC-DoT\cite{gadot2025rl} &  & \checkmark & \checkmark & \checkmark &  & \checkmark & \checkmark &  &  &  &  &  &  &  &  & &  &  &  &  &  &  &  & \checkmark & \checkmark \\
SEC-VCM\cite{symm_vcm2024} & \checkmark &  &  &  &  & \checkmark &  & \checkmark &  &  &  &  & \checkmark &  & \checkmark & &  &  &  &  &  &  &  & \checkmark & \checkmark \\
SMR\cite{satisfied_machine_ratio2022} & \checkmark &  & \checkmark & \checkmark &  &  &  &  & \checkmark & \checkmark & \checkmark & \checkmark &  &  & \checkmark & &  & \checkmark & \checkmark &  & \checkmark & \checkmark &  &  & \checkmark \\
Entropic Student\cite{entropic_student} &  &  & \checkmark &  &  &  & \checkmark &  & \checkmark &  &  &  &  &  &  & & \checkmark & \checkmark &  &  &  &  &  &  &  \\
SC2 Benchmark\cite{matsubara2022sc2} & \checkmark &  &  &  &  &  & \checkmark &  & \checkmark &  & \checkmark &  &  &  & \checkmark & & \checkmark & \checkmark & \checkmark &  &  &  &  &  &  \\
J4D\cite{zheng2026learned} &  &  &  &  &  &  & \checkmark &  & \checkmark &  & \checkmark & \checkmark &  &  & \checkmark & & \checkmark &  & \checkmark &  &  &  &  &  & \checkmark \\
CfM RD Theory\cite{tpami} & \checkmark & \checkmark &  &  &  &  & \checkmark &  & \checkmark & \checkmark & \checkmark &  &  &  & \checkmark & & \checkmark & \checkmark &  &  &  &  &  &  &  \\
Task-Switchable Pre-Proc.\cite{multitask_preprocess_ICM} & \checkmark & \checkmark &  &  &  &  &  &  &  &  &  &  &  &  & \checkmark & &  & \checkmark &  &  &  &  &  &  &  \\
Lossy-for-Lossless\cite{dubois2021lossy} &  &  &  &  &  &  &  &  &  &  &  &  & \checkmark &  & \checkmark & & \checkmark &  &  &  &  &  &  &  & \checkmark \\
Cross-Arch.\ UFC\cite{gao2025cross} &  &  &  &  &  &  &  &  & \checkmark &  &  &  &  & \checkmark &  & & \checkmark &  &  &  &  &  &  &  &  \\
FrankenSplit\cite{frankensplit} &  &  &  &  &  &  &  &  & \checkmark &  & \checkmark & \checkmark &  &  &  & & \checkmark &  &  &  &  &  &  &  & \checkmark \\
Pre-Transform ICM\cite{pre_transform_icm} &  &  &  &  &  &  &  &  &  & \checkmark &  &  &  &  &  & & \checkmark &  &  &  &  &  &  &  & \checkmark \\
\bottomrule
\end{tabular}
\end{adjustbox}
\end{table*}

The wealth of models and inconsistent evaluation approaches lead to various challenges of their own. First and foremost, it makes it difficult for the community to evaluate a proposed CfM codec for its merits in a reliable way, leaving most non-standards based work hard to adopt for practical use cases. Second, it fails to address the significance of the task-model itself on the codec's performance: Is it possible that two equally performing task-models will vary greatly in compressibility? Can a codec designed for one task-model successfully be utilized by another, and if so under which conditions? For a given codec, does absolute task performance or relative degradation track bitrate more closely? These questions remain largely unanswered today, with few exceptions such as\cite{satisfied_machine_ratio2022, wang2025image} which will be discussed below.

To address the above, we present the CFM-Model-Zoo, a single library containing hundreds of models in various computer vision tasks, based on OpenMMLab\cite{openmmlab}. The CFM-Model-Zoo supports both pixel-domain and feature/token domain codecs, and each model in the zoo can be split at several points depending on its structure. Using our model-zoo we compare the performance of a single codec design across 25 different task-models: 8 in semantic segmentation and 17 in object detection (of which 5 also perform instance segmentation). We demonstrate that a single training recipe fails to be optimal for all task-models, even when the codec weights are re-trained, and observe the performance of codecs when evaluated on unseen task-models of the same family. 
\vspace{-0.6cm}
\Section{Previous Work}\label{sec:previous_work}
\vspace{-0.3cm}
Table~\ref{tbl:publications} is presented to demonstrate the breadth of task-models and datasets used in the field of CfM, and not as a comprehensive review of existing CfM codecs. Instead, we focus on previous work that seeks to examine the effects of the task-model on the underlying CfM codec and its design choices. 

To the best of our knowledge, the broadest such work is\cite{satisfied_machine_ratio2022} in which the authors utilized several human-centric image and video codecs with a small, blackbox-style adaptation (quality selection) to create a pixel-domain CfM. The authors defined the satisfied machine ratio (SMR) as a measure of how many task-models continue to preserve their uncompressed prediction (to a desired degree of confidence) when using compressed pixel-domain inputs. Throughout their work \cite{satisfied_machine_ratio2022} demonstrate that optimizing a CfM codec for some models may not be helpful for others and even detrimental. Their experiments involved 72 different image classifiers and 98 object detectors. \cite{satisfied_machine_ratio2022} presents a very strong examination of the effects of task-models on pixel-domain compression, but does not include any work in the feature-domain CfM, which our work focuses on. 

FrankenSplit\cite{frankensplit} examines feature-domain task-model effects in image classification using three families - ResNet\cite{resnet}, SWIN\cite{swin_transformer}, and ConvNeXt\cite{convnext}. They demonstrate near complete collapse of classification accuracy when utilizing their trained codec on features extracted from an unseen task model or decoded to an unseen task-model. Nonetheless, \cite{frankensplit} proposes several adaptation methods to improve cross-model usability on both the encoder and decoder side. Unlike our work\cite{frankensplit} is limited to the simple image classification problem and uses a single split-point for each model. In another work limited to classification\cite{gao2025cross} create a balanced training process to support compressing features for a ResNet or DINOv2\cite{oquab2024dinov2} classifier with a single codec.

The SC2\cite{matsubara2022sc2} attempts to create a unified benchmark for evaluating feature-domain CfM while balancing rate, accuracy, and encoder complexity, as well as a published evaluation package in Python. Unfortunately, \cite{matsubara2022sc2} pre-selects well established, older task models for each task similarly to the CfM standards. In\cite{fischer2025boosting} the authors examine the change in RD performance when a network optimized for Mask R-CNN\cite{he2017mask} and a ResNet50\cite{resnet} is evaluated on a different task-model and find that many benefits remain so long as the new task model shares the ResNet backbone while switching to models trained with a different backbone leads to worse performance even than using the traditional human-centric codec VTM\cite{vtm239}. \cite{zheng2026learned} creates a model for JPEG\cite{wallace1992jpeg} based pixel-domain CfM codec for multiple tasks and models (retraining their method per dataset/task) but without specific reference to the effects of each model and/or task.

\cite{wang2025image} does not address CfM specifically, but it does investigate the effects of a variety of pixel-domain distortions, including JPEG\cite{wallace1992jpeg} compression on a wide combination of tasks including image classification, object detection and instance segmentation. The authors present a region aware machine centric image quality assessment (RA-MIQA) to predict task performance based on the input image quality. While not directly applicable or comparable to our work, their RA-MIQA could potentially be used as a label-free proxy for training a pixel-domain CfM codec for a variety of task-models at once.

\Section{The Compression for Machines Model Zoo}

One of the main contributions of this paper is the creation and publication of a large corpus of pre-split models to facilitate training and evaluation of CfM codecs - The CFM-Model-Zoo. Currently, our model-zoo is based on OpenMMLab\cite{openmmlab} which offers a large selection of models in many CV tasks such as object detection (MMDet)\cite{openmmlab} and semantic segmentation (MMSeg)\cite{mmseg2020}. We take advantage of the fact that many modern CV task-models utilize a handful of feature extraction architectures such as ResNet\cite{resnet}, or SWIN\cite{swin_transformer}. Thus, by manually splitting each backbone, and correctly integrating our split backbone into the original models we have effectively created many split task-models. 

To facilitate simple adaptation of our CFM-Model-Zoo we have created a simple and straightforward API for each split model, for an almost model-agnostic user experience in both training and inference. The API includes a model builder that takes any valid MMDet or MMSeg model configuration and corresponding weights\footnote{For most MMSeg and MMDet models, a simple string describing their config name is sufficient and our builder will download the config and weights from the OpenMMLab interface}, checks that the backbone is among our split classes and returns a split version of the same model (the split point itself can be changed at any point after construction). Each split model then supports the following new methods: 
\begin{itemize}
    \item \texttt{feature\_frontend(data)} - Take input data produced by MMDet or MMSeg data loaders and return the split features and any necessary metadata. 
    \item \texttt{feature\_backbone(data)} - Take split features and return the output of the entire backbone - often a list of multiscale features.
    \item \texttt{backend(data, *, mode, **kwargs)} - Take split features and return output based on the mode: 'raw' mode returns model outputs (such as classification logits, candidate object boxes, etc.); 'loss' mode returns the original task loss (\texttt{individual\_losses = True} returns unreduced losses per input); and 'inference' mode returns the task labels given by the full model backend.
\end{itemize}
CFM-Model-Zoo is available at \url{https://github.com/picagrad/CFM-Model-Zoo}
\vspace{-0.2cm}
\Section{Experiments}
\vspace{-0.2cm}
Our experimental validation of the CFM-Model-Zoo uses it to train codecs for 25 different task models with ResNet or SWIN backbones (9 ResNet, 5 SWIN-T and 3 SWIN-L detectors; 4 ResNet and 4 SWIN-T segmenters), with various task-specific heads (each with different weights fine-tuned for its task) and demonstrates that codec behavior varies across the cohort. First, we observe the variety of training outcomes given a single procedure, demonstrating that a single configuration leads to excellent RA performance for some models and a complete collapse of training for others. Next, we observe commonalities in rate-accuracy across task-models with specific attention to trends among those with similar backbones, and demonstrate that within those families relative RA can be attributed to the codec and training procedure itself. Finally, we explore the behavior of our codecs on task-models unseen during training. \textbf{These insights, alongside the CFM-Model-Zoo library itself, are our main contribution}, more so than our proposed codec itself or its resulting RA performance.
\vspace{-0.3cm}
\subsection*{Proposed Codec \& Experimental Setup}
In order to focus on effects of the task-model on CfM, we train all task-models on the same codec structure. Our proposed codec for each method is the variation of ELIC\cite{he2022elic} for CfM that we first introduced in\cite{tpami}, which we name efficient learned feature compression (ELFC). ELFC shares all structures with ELIC except the following differences - 3 analysis and synthesis blocks (4 in ELIC), 120 bottleneck channels (320 in ELIC), and a wider input layer accounting for the number of feature channels in the relevant backbone. ELFC's SWIN variation also adds a PatchEmbed layer at the output and a simplified inverse (to convert SWIN tokens into spatial features) at the input. Furthermore, we incorporate variable rate coding via a slightly modified version of QVRF\cite{qvrf} which we call Group-QVRF (GQVRF). GQVRF uses the exact pre-quantization scaling step of QVRF but allows a different scale for each channel group in the ELFC entropy model. 

All models are split at the cut point=1 (the first block of their respective backbones) and trained with a rate-distortion loss:
$\mathcal{L} =R+\sum_B\frac{\lambda_iD_i}{B}.$ Here, R is estimated rate; B is the batch size; $D_i$ is the per-image mean of MSE at each backbone feature, and $\lambda_i$ is a Lagrange multiplier balancing rate and distortion. During initial stages $\lambda_i = \lambda_{ref}$ for all images in a batch, after which it is sampled, per image, from a log-uniform distribution gradually expanding to $[\lambda_{min},\lambda_{max}]$. Additionally, inspired by the post-training fit in\cite{qvrf}, GQVRF's per group scaler $S_j$ is a continuous function of $\lambda$: $S_j = a_{0,j} +a_{1,j}\sqrt{\frac{\lambda}{\lambda_{ref}}}$, where $a_{0/1,j}$ are learned parameters per group. All models used a WSD\cite{wsd} learning rate schedule. 

The first experiment trains all models with as little deviation in hyperparameters as possible, all models were trained with $\lambda_{ref}=5$ and $\lambda\sim\text{log uniform}[0.05,10]$. Detection models and segmentation models were trained on the COCO2017\cite{COCO} and ADE20K\cite{zhou_ade20k_2017} training sets respectively. Each codec was evaluated on the corresponding validation set using the appropriate metric (mAP for detection, mIoU for segmentation). During evaluation, GQVRF scaling values were selected adaptively to maximize coverage in the active part of the rate-accuracy curve. 

    Each codec was compared with human-centric pixel-domain codecs: VTM~\cite{vtm239}, BPG~\cite{bpg098}, both with QPA enabled\footnote{QPA is default for BPG but not for VTM and accounts for $\sim$ 15\% BD-rate savings.} and JPEG\cite{wallace1992jpeg}. Due to space constraints, individual rate-accuracy curves are omitted, but can be found in our reproduction repository with the detailed list of task-models and training and evaluation code at \url{https://github.com/picagrad/Compression-for-which-Machine}. The overall performance of the codecs trained in this iteration is shown in Table~\ref{tbl:BD-rates} using the average BD-rate\cite{Bjontegaard} compared with VTM\cite{vtm239} and BPG\cite{bpg098}. We include BD-rate over the entire RA curve and BD-rate limited to the operationally useful portion of the curve where task-model performance is at least 90\% of its uncompressed baseline. During this "unified recipe" training iteration, codecs assigned to 4 detectors and 1 segmenter failed completely or partially, never reaching above 90\% of task performance at any rate or $\lambda$ value (and some collapsed). 
    To calculate BD-rates for cohorts including these failed codecs, we used an anchor fallback - for qualities beyond its plateau, a failed codec was replaced with a 0\% BD-rate gain for aggregation. This is a lenient convention and thus understates the importance of correctly choosing $\lambda$.

\begin{table}[t]
\caption{Mean and standard deviation of BD-rate and BD-rate90\% of ELFC-GQVRF in each task metric with anchor fallbacks. Mask2Former's\cite{cheng_mask2former_2022} semi-collapsed run is kept for illustrative purposes.}
\label{tbl:BD-rates}
\centering
\small
\setlength{\tabcolsep}{4pt}
\resizebox{\linewidth}{!}{%
\begin{tabular}{lrlrrrr}
\toprule
 & & & \multicolumn{2}{c}{vs.\ VTM (QPA)} & \multicolumn{2}{c}{vs.\ BPG} \\
\cmidrule(lr){4-5}\cmidrule(lr){6-7}
Runs & Collapsed & $\lambda$ range & BD-rate & $\geq90\%$ & BD-rate & $\geq90\%$ \\
\midrule
\multicolumn{7}{l}{\textit{Segmentation (ADE20K, mIoU; 8 models)}} \\
Unified recipe & 1 & [0.05, 10] & $-62.9\pm25.7$ & $-67.9\pm27.7$ & $-67.0\pm27.3$ & $-70.7\pm28.7$ \\
Fine-tuned & -- & [0.05, 500] & $-70.9\pm3.4$ & $-77.7\pm4.1$ & $-75.7\pm2.4$ & $-81.0\pm3.2$ \\
\midrule
\multicolumn{7}{l}{\textit{Detection (COCO, mAP; 17 models)}} \\
Unified recipe & 4 & [0.05, 10] & $-60.1\pm18.7$ & $-50.5\pm30.0$ & $-68.8\pm19.4$ & $-56.0\pm32.6$ \\
Fine-tuned & -- & [0.05, 100] & $-64.8\pm10.6$ & $-68.1\pm9.5$ & $-74.1\pm8.0$ & $-74.9\pm7.4$ \\
Mask2Former-R50 $\lambda_{ref}=5$  & -- & [0.05, 10] & $-52.6$ & -- & $-62.8$ & -- \\
\bottomrule
\end{tabular}}
\end{table}

The first insight stemming from this experiment is that, even when retraining the codec to each task-model, a single recipe is far from optimal. Moreover, in some cases it can even lead to fully collapsed and unusable CfM codecs. To neutralize the effects of the training recipe, we retrain each collapsed model and a small handful of underperforming models with more adequate $\lambda$-ranges (maintaining all other training parameters identical). The results, appearing in Table~\ref{tbl:BD-rates} as fine-tuned show no collapsed codecs, which leads to higher average BD-rate performance and much lower spread between codecs (most of which was caused by the collapsed models). For illustrative reasons, we additionally included one semi-collapsed codec from the unified recipe in the table, trained with Mask2Former-R50\cite{cheng_mask2former_2022}.

\begin{figure}[t]
    \centering
    \begin{minipage}[t]{0.49\linewidth}
      \centering
      \includegraphics[width=\linewidth]{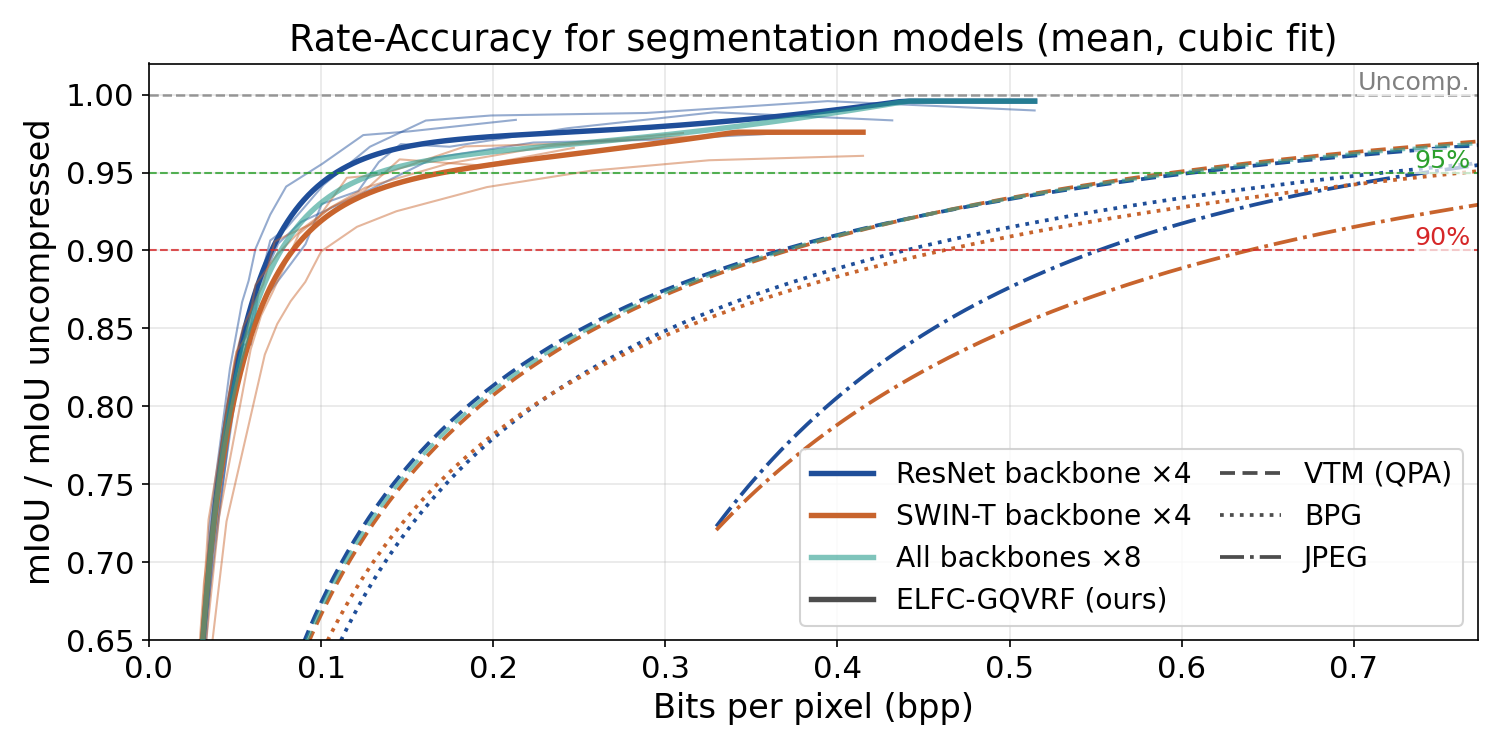}
    \end{minipage}\hfill
    \begin{minipage}[t]{0.49\linewidth}
      \centering
      \includegraphics[width=\linewidth]{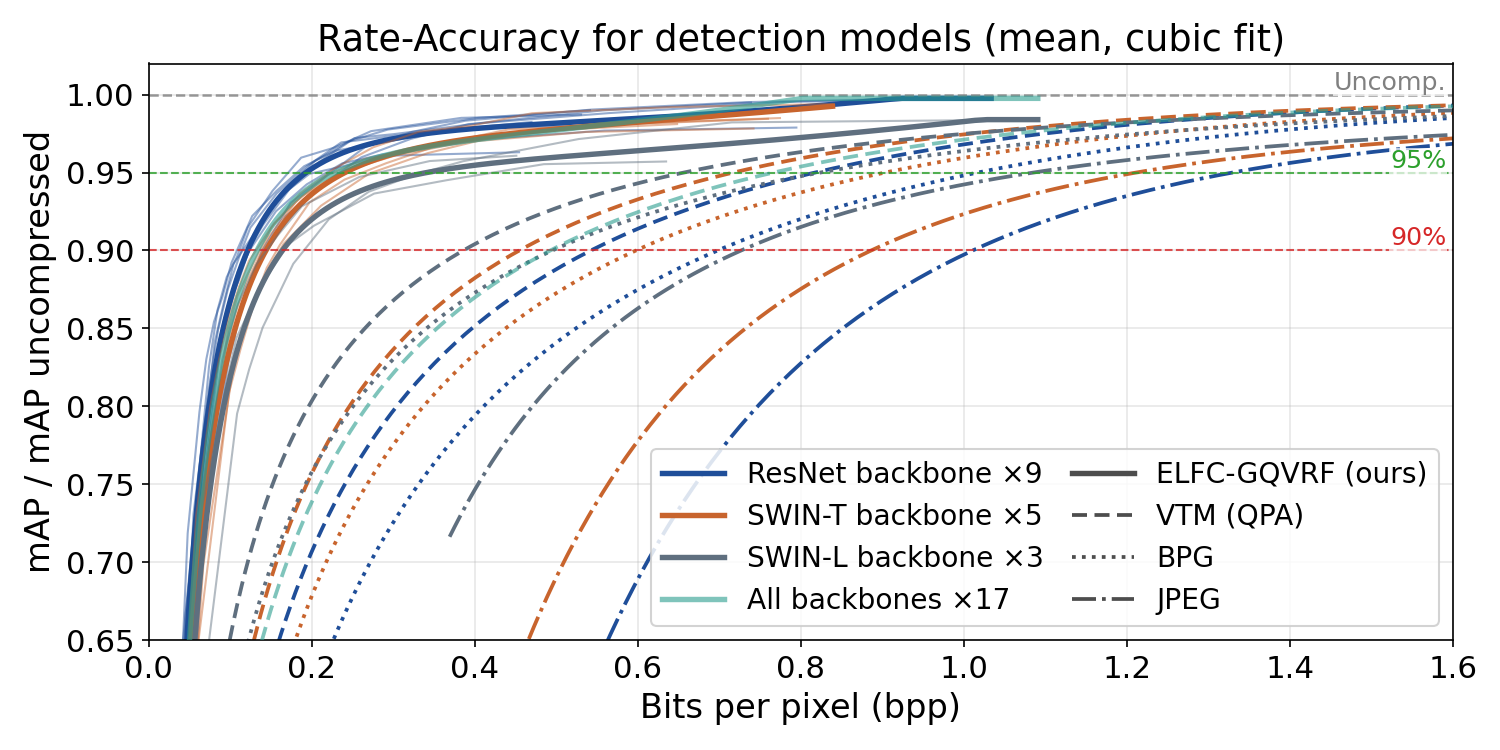}
    \end{minipage}
    \caption{Overall and per-family average rate-accuracy curves for segmenters (left) and detectors (right). Thin lines are individual models while thick lines are averaged.}
    \label{fig:mean_rd_summary}
  \end{figure}

Given the fine-tuned codec results, we compare three possible variations of the task metric to see which yields the least model-dependent rate-accuracy curve: absolute, difference with respect to the uncompressed baseline, and ratio to the uncompressed baseline. For each metric, we calculate the average spread in bitrate at 5 points of equal metric value (using the 10, 25, 50, 75, and 90\textsuperscript{th} percentiles in the overlapping range of the different codecs). 'Ratio' is the least task-model dependent with spreads of 12\% and 17\% for segmentation and detection, respectively; closely followed by 'difference' with 13\% and 24\%; while the 'absolute' metric gives much higher spreads of 18\% and 39\%. To display a single RA curve for the various codecs we follow the underlying model behind BD-rate, and use a cubic fit between the relative task metric and log-rate, while down-weighting rate-areas covered by only a few models. Figure~\ref{fig:mean_rd_summary} shows the averaged RA curves for each task and further separated by backbone family.

\begin{figure}[t]
    \centering
    \includegraphics[width=\linewidth,height=0.225\textheight,keepaspectratio]{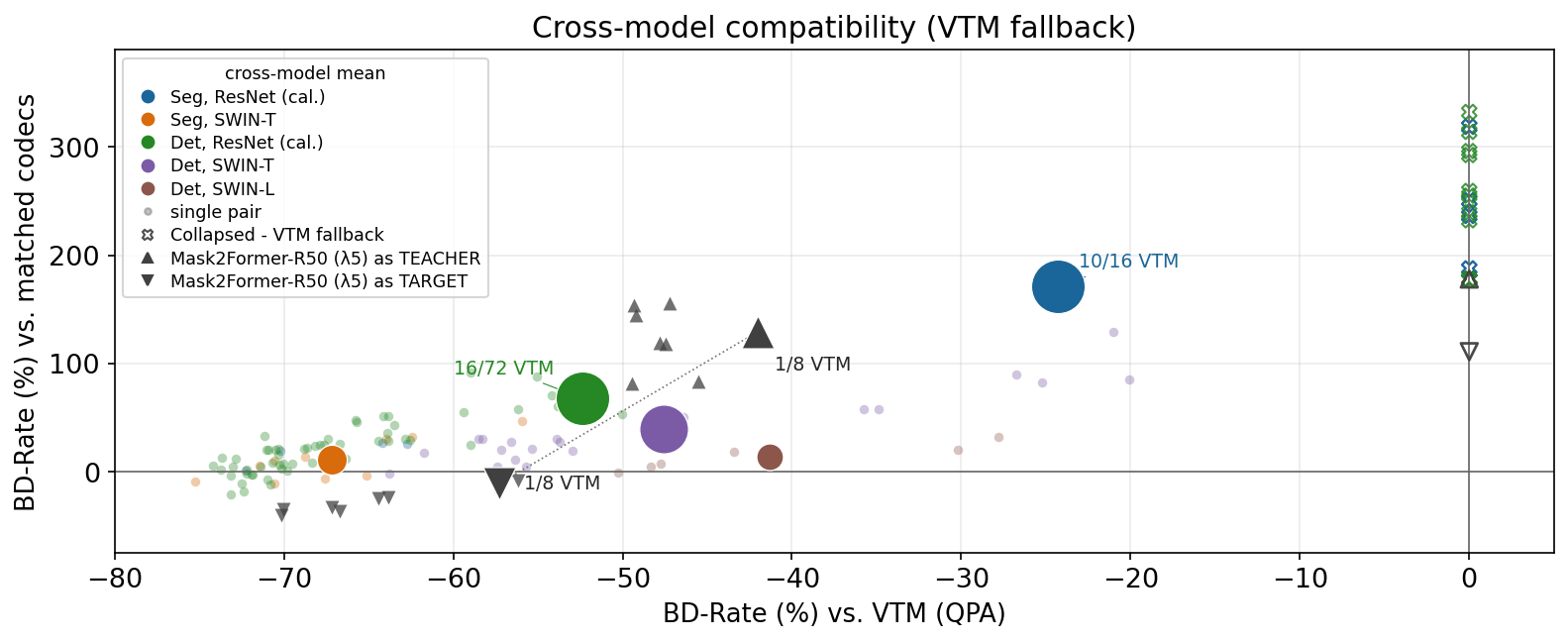}
    \caption{Cross-model BD-rate averages and individual pairs - symbol sizes represent spread within each family. (cal.) represents per-channel calibration.}
    \label{fig:cross_model_vtm_fallback}
  \end{figure}

For our final experiment, we test the performance of each codec on all other unseen task-models with the same backbone of its same CV task utilizing the same adaptive scale selection protocol as before. The task-model on which the codec was trained is referred to as the teacher and the task-model on which it was evaluated is the target. We evaluate every teacher-target pair's BD-rate compared with the VTM anchor and compared with the matched pairing (where teacher and target are identical). As before, collapsed pairings are replaced with the VTM fallback to avoid null values for BD-rate. We find that a simple per-channel mean and scale calibration of the input features from the target to the teacher and back improves performance greatly for ResNet backbone codecs but leaves SWIN backbone unchanged. Figure~\ref{fig:cross_model_vtm_fallback} shows both the average values by backbone family and every individual (including fallbacks and their counts). Interestingly, codecs with SWIN based teachers transfer far better to unseen task-models with zero pairs collapsing across both tasks. Contrastingly, codecs with a ResNet based segmentation teacher require the VTM fallback in more than half of the measured pairs. Mask2Former-R50\cite{cheng_mask2former_2022} model, pre-finetuning matched codec is used as an illustrative outlier in which all but one codec with a different teacher outperformed the matched counterpart.
  \vspace{-0.2cm}
\Section{Summary}
\vspace{-0.2cm}
Identifying a need for an accessible modern library of split computer vision task-models, we presented the CfM-Model-Zoo, containing hundreds of customizable pre-split models across two CV tasks with verified identical performance to their unsplit counterparts. We create a uniform convenient API for training and inference of split models and utilize that to explore several key questions in training and evaluation of CfM codecs. We show that even when creating a specific codec for each task-model individually - per-model adaptations to training procedure may be necessary. Furthermore, we show that relative performance tracks bitrate consistently across task-models, at least for our proposed codec. Finally, we explore the performance of codecs trained on a single teacher across multiple unseen task-models showing a mix of success and failures. Our study is nonetheless limited to one codec architecture and split point on two CV tasks and only ResNet/SWIN backbones. We analyze a single training run per codec, and have yet to employ any training-time adaptations to improve generalization to unseen task-models. We hope that the CFM-Model-Zoo will enable us and the compression community to address these limitations, deepen the understanding of the task-model effects on CfM performance, and create robust model-agnostic feature codecs in the near future.

\Section{References}
\newcommand{\BIBdecl}{\footnotesize} 
\makeatletter
\renewcommand\@biblabel[1]{[#1]\hfill}   
\makeatother

\setlength{\labelsep}{0.4em}  

\bibliographystyle{IEEEtran}
\bibliography{merged_refs}

@inproceedings{COCO,
  author    = {Lin, Tsung-Yi and others},
  title     = {Microsoft {COCO}: Common Objects in Context},
  booktitle = {Proc. Eur. Conf. Comput. Vis. (ECCV)},
  month     = sep,
  year      = {2014},
}

@misc{Redmon2018_yolov3,
  author       = {Joseph Redmon and Ali Farhadi},
  title        = {{YOLOv3}: An Incremental Improvement},
  howpublished = {arXiv:1804.02767},
  month        = apr,
  year         = {2018},
}

@article{imagenet2015,
  author  = {O. Russakovsky and others},
  title   = {{ImageNet Large Scale Visual Recognition Challenge}},
  journal = {Int. J. Comput. Vis.},
  volume  = {115},
  number  = {3},
  pages   = {211--252},
  month   = dec,
  year    = {2015},
  doi     = {10.1007/s11263-015-0816-y},
}

@misc{vgg,
  author       = {Simonyan, Karen and Zisserman, Andrew},
  title        = {Very deep convolutional networks for large-scale image recognition},
  howpublished = {arXiv:1409.1556},
  month        = sep,
  year         = {2014},
}

@inproceedings{dubois2021lossy,
  author    = {Dubois, Yann and Bloem-Reddy, Benjamin and Ullrich, Karen and Maddison, Chris J},
  title     = {Lossy compression for lossless prediction},
  booktitle = {Adv. Neural Inf. Process. Syst. (NeurIPS)},
  volume    = {34},
  pages     = {14014--14028},
  month     = dec,
  year      = {2021},
}

@inproceedings{balle2017end,
  author    = {Ball{\'e}, Johannes and Laparra, Valero and Simoncelli, Eero},
  title     = {End-to-end optimized image compression},
  booktitle = {Proc. Int. Conf. Learn. Represent. (ICLR)},
  month     = apr,
  year      = {2017},
}

@inproceedings{ren2016faster,
  author    = {Ren, Shaoqing and He, Kaiming and Girshick, Ross and Sun, Jian},
  title     = {Faster R-CNN: Towards Real-Time Object Detection with Region Proposal Networks},
  booktitle = {Adv. Neural Inf. Process. Syst. (NIPS)},
  volume    = {28},
  month     = dec,
  year      = {2015},
}

@inproceedings{he2017mask,
  author    = {He, Kaiming and Gkioxari, Georgia and Doll{\'a}r, Piotr and Girshick, Ross},
  title     = {Mask {R-CNN}},
  booktitle = {Proc. IEEE Int. Conf. Comput. Vis. (ICCV)},
  pages     = {2961--2969},
  month     = oct,
  year      = {2017},
}

@inproceedings{resnet,
  author    = {He, Kaiming and Zhang, Xiangyu and Ren, Shaoqing and Sun, Jian},
  title     = {Deep residual learning for image recognition},
  booktitle = {Proc. IEEE Conf. Comput. Vis. Pattern Recognit. (CVPR)},
  pages     = {770--778},
  month     = jun,
  year      = {2016},
}

@misc{Bjontegaard,
  author       = {G. Bj\o{}ntegaard},
  title        = {Calculation of average {PSNR} differences between {RD}-curves},
  howpublished = {ITU-T SG16/Q6 VCEG, Doc. VCEG-M33},
  month        = apr,
  year         = {2001},
}

@inproceedings{he2022elic,
  author    = {He, Dailan and Yang, Ziming and Peng, Weikun and Ma, Rui and Qin, Hongwei and Wang, Yan},
  title     = {ELIC: Efficient learned image compression with unevenly grouped space-channel contextual adaptive coding},
  booktitle = {Proc. IEEE/CVF Conf. Comput. Vis. Pattern Recognit. (CVPR)},
  pages     = {5718--5727},
  month     = jun,
  year      = {2022},
}

@article{wallace1992jpeg,
  author  = {Wallace, Gregory K},
  title   = {The JPEG still picture compression standard},
  journal = {IEEE Trans. Consum. Electron.},
  volume  = {38},
  number  = {1},
  pages   = {xviii--xxxiv},
  month   = feb,
  year    = {1992},
}

@inproceedings{swin_transformer,
  author    = {Liu, Ze and others},
  title     = {Swin Transformer: Hierarchical Vision Transformer Using Shifted Windows},
  booktitle = {Proc. IEEE/CVF Int. Conf. Comput. Vis. (ICCV)},
  pages     = {10012--10022},
  month     = oct,
  year      = {2021},
}

@inproceedings{entropic_student,
  author    = {Matsubara, Yoshitomo and Yang, Ruihan and Levorato, Marco and Mandt, Stephan},
  title     = {Supervised Compression for Resource-Constrained Edge Computing Systems},
  booktitle = {Proc. IEEE/CVF Winter Conf. Appl. Comput. Vis. (WACV)},
  pages     = {2685--2695},
  month     = jan,
  year      = {2022},
}

@misc{matsubara2022sc2,
  author       = {Matsubara, Yoshitomo and Yang, Ruihan and Levorato, Marco and Mandt, Stephan},
  title        = {{SC2} Benchmark: Supervised Compression for Split Computing},
  howpublished = {arXiv:2203.08875},
  month        = mar,
  year         = {2022},
}

@article{frankensplit,
  author  = {Furutanpey, Alireza and Raith, Philipp and Dustdar, Schahram},
  title   = {FrankenSplit: Efficient Neural Feature Compression With Shallow Variational Bottleneck Injection for Mobile Edge Computing},
  journal = {IEEE Trans. Mobile Comput.},
  volume  = {23},
  number  = {12},
  pages   = {10770--10786},
  month   = dec,
  year    = {2024},
  doi     = {10.1109/TMC.2024.3381952},
}

@inproceedings{pre_transform_icm,
  author    = {Suzuki, Satoshi and Takagi, Motohiro and Hayase, Kazuya and Onishi, Takayuki and Shimizu, Atsushi},
  title     = {Image Pre-Transformation for Recognition-Aware Image Compression},
  booktitle = {Proc. IEEE Int. Conf. Image Process. (ICIP)},
  pages     = {2686--2690},
  month     = sep,
  year      = {2019},
  doi       = {10.1109/ICIP.2019.8803275},
}

@article{multitask_preprocess_ICM,
  author  = {Yang, Mingyi and others},
  title   = {Task-Switchable Pre-Processor for Image Compression for Multiple Machine Vision Tasks},
  journal = {IEEE Trans. Circuits Syst. Video Technol.},
  volume  = {34},
  pages   = {6416--6429},
  month   = jul,
  year    = {2024},
  doi     = {10.1109/TCSVT.2023.3348995},
}

@inproceedings{convnext,
  author    = {Liu, Zhuang and Mao, Hanzi and Wu, Chao-Yuan and Feichtenhofer, Christoph and Darrell, Trevor and Xie, Saining},
  title     = {A convnet for the 2020s},
  booktitle = {Proc. IEEE/CVF Conf. Comput. Vis. Pattern Recognit. (CVPR)},
  pages     = {11976--11986},
  month     = jun,
  year      = {2022},
}

@inproceedings{qvrf,
  author    = {Tong, Kedeng and Wu, Yaojun and Li, Yue and Zhang, Kai and Zhang, Li and Jin, Xin},
  title     = {QVRF: A Quantization-Error-Aware Variable Rate Framework for Learned Image Compression},
  booktitle = {Proc. IEEE Int. Conf. Image Process. (ICIP)},
  pages     = {1310--1314},
  month     = oct,
  year      = {2023},
  doi       = {10.1109/ICIP49359.2023.10222717},
}

@article{tpami,
  author  = {Harell, Alon and others},
  title   = {Rate-Distortion Theory in Coding for Machines and Its Applications},
  journal = {IEEE Trans. Pattern Anal. Mach. Intell.},
  volume  = {47},
  number  = {7},
  pages   = {5501--5519},
  month   = jul,
  year    = {2025},
  doi     = {10.1109/TPAMI.2025.3548516},
}

@inproceedings{retinanet,
  author    = {Lin, Tsung-Yi and Goyal, Priya and Girshick, Ross and He, Kaiming and Doll{\'a}r, Piotr},
  title     = {Focal Loss for Dense Object Detection},
  booktitle = {Proc. IEEE Int. Conf. Comput. Vis. (ICCV)},
  pages     = {2980--2988},
  month     = oct,
  year      = {2017},
  doi       = {10.1109/ICCV.2017.324},
}

@misc{openmmlab,
  author       = {Chen, Kai and others},
  title        = {{MMDetection}: {Open MMLab} Detection Toolbox and Benchmark},
  howpublished = {arXiv:1906.07155},
  month        = jun,
  year         = {2019},
}

@inproceedings{clip,
  author    = {Radford, Alec and others},
  title     = {Learning transferable visual models from natural language supervision},
  booktitle = {Proc. Int. Conf. Mach. Learn. (ICML)},
  pages     = {8748--8763},
  month     = jul,
  year      = {2021},
}

@inproceedings{compressai_vision2025,
  author    = {Choi, Hyomin and Han, Heeji and Rosewarne, Chris and Racap{\'e}, Fabien},
  title     = {{CompressAI-Vision}: Open-Source Software to Evaluate Compression Methods for Computer Vision Tasks},
  booktitle = {Proc. IEEE Int. Conf. Image Process. Workshops (ICIPW)},
  pages     = {434--439},
  month     = sep,
  year      = {2025},
  doi       = {10.1109/ICIPW68931.2025.11386316},
}

@inproceedings{efficient_fcm_iscas2025,
  author    = {Eimon, Md Eimran Hossain and others},
  title     = {Efficient Feature Compression for Machines with Global Statistics Preservation},
  booktitle = {Proc. IEEE Int. Symp. Circuits Syst. (ISCAS)},
  pages     = {1--5},
  month     = may,
  year      = {2025},
  doi       = {10.1109/ISCAS56072.2025.11043278},
}

@inproceedings{merlos2025feature,
  author    = {Merlos, Juan and Racap{\'e}, Fabien and Choi, Hyomin and Ulhaq, Mateen and Kalva, Hari},
  title     = {Feature Compression for Machines with Range-Based Channel Truncation and Frame Packing},
  booktitle = {Proc. Data Compress. Conf. (DCC)},
  pages     = {392},
  month     = mar,
  year      = {2025},
  doi       = {10.1109/DCC62719.2025.00079},
}

@article{symm_vcm2024,
  author  = {Sun, Yuxiao and others},
  title   = {Symmetric Entropy-Constrained Video Coding for Machines},
  journal = {IEEE Trans. Image Process.},
  volume  = {35},
  pages   = {6915--6930},
  year    = {2026},
  doi     = {10.1109/TIP.2026.3705185},
}

@article{satisfied_machine_ratio2022,
  author  = {Zhang, Qi and others},
  title   = {Perceptual Video Coding for Machines via Satisfied Machine Ratio Modeling},
  journal = {IEEE Trans. Pattern Anal. Mach. Intell.},
  volume  = {46},
  number  = {12},
  pages   = {7651--7668},
  month   = dec,
  year    = {2024},
  doi     = {10.1109/TPAMI.2024.3393633},
}

@inproceedings{wang_jde_2020,
  author    = {Zhongdao Wang and Liang Zheng and Yixuan Liu and Yali Li and Shengjin Wang},
  title     = {Towards Real-Time Multi-Object Tracking},
  booktitle = {Proc. Eur. Conf. Comput. Vis. (ECCV)},
  pages     = {107--122},
  month     = aug,
  year      = {2020},
}

@inproceedings{zhang_bytetrack_2022,
  author    = {Yifu Zhang and others},
  title     = {{ByteTrack}: Multi-Object Tracking by Associating Every Detection Box},
  booktitle = {Proc. Eur. Conf. Comput. Vis. (ECCV)},
  pages     = {1--21},
  month     = oct,
  year      = {2022},
  doi       = {10.1007/978-3-031-20047-2_1},
}

@inproceedings{lu_rtmo_2024,
  author    = {Zehao Lu and others},
  title     = {{RTMO}: Towards High-Performance One-Stage Real-Time Multi-Person Pose Estimation},
  booktitle = {Proc. IEEE/CVF Conf. Comput. Vis. Pattern Recognit. (CVPR)},
  pages     = {1491--1500},
  month     = jun,
  year      = {2024},
  doi       = {10.1109/CVPR52733.2024.00148},
}

@misc{chen_deeplabv3_2017,
  author       = {Liang-Chieh Chen and George Papandreou and Florian Schroff and Hartwig Adam},
  title        = {Rethinking Atrous Convolution for Semantic Image Segmentation},
  howpublished = {arXiv:1706.05587},
  month        = jun,
  year         = {2017},
}

@inproceedings{cheng_mask2former_2022,
  author    = {Bowen Cheng and Ishan Misra and Alexander G. Schwing and Alexander Kirillov and Rohit Garg},
  title     = {Masked-Attention Mask Transformer for Universal Image Segmentation},
  booktitle = {Proc. IEEE/CVF Conf. Comput. Vis. Pattern Recognit. (CVPR)},
  pages     = {1280--1289},
  month     = jun,
  year      = {2022},
  doi       = {10.1109/CVPR52688.2022.00135},
}

@article{everingham_voc_2010,
  author  = {Mark Everingham and Luc {Van Gool} and Christopher K. I. Williams and John Winn and Andrew Zisserman},
  title   = {The {Pascal Visual Object Classes (VOC)} Challenge},
  journal = {Int. J. Comput. Vis.},
  volume  = {88},
  number  = {2},
  pages   = {303--338},
  month   = jun,
  year    = {2010},
  doi     = {10.1007/s11263-009-0275-4},
}

@article{kuznetsova_openimages_2020,
  author  = {Alina Kuznetsova and others},
  title   = {The Open Images Dataset {V4}: Unified Image Classification, Object Detection, and Visual Relationship Detection at Scale},
  journal = {Int. J. Comput. Vis.},
  volume  = {128},
  number  = {7},
  pages   = {1956--1981},
  month   = jul,
  year    = {2020},
  doi     = {10.1007/s11263-020-01316-z},
}

@inproceedings{benenson2019large,
  author    = {Benenson, Rodrigo and Popov, Stefan and Ferrari, Vittorio},
  title     = {Large-Scale Interactive Object Segmentation with Human Annotators},
  booktitle = {Proc. IEEE/CVF Conf. Comput. Vis. Pattern Recognit. (CVPR)},
  pages     = {11692--11701},
  month     = jun,
  year      = {2019},
  doi       = {10.1109/CVPR.2019.01197},
}

@article{choi_sfuhw_2021,
  author  = {Hyomin Choi and Saeed Ranjbar Alvar and Ivan V. Baji{\'c} and others},
  title   = {{SFU-HW-Objects-v1}: A Dataset for Evaluating Object Detection in Compressed Video},
  journal = {Data Brief},
  volume  = {34},
  year    = {2021},
}

@misc{xu_tvd_2021,
  author       = {Nan Xu and Dake Liu and Joern Ostermann},
  title        = {{TVD}: Tracking Video Dataset for Evaluation of Learned Video Compression},
  howpublished = {arXiv:2105.05961},
  month        = may,
  year         = {2021},
}

@misc{lin_hieve_2020,
  author       = {Wei Lin and others},
  title        = {{HiEve}: A Large-Scale Benchmark for Human-Centric Video Analysis in Complex Events},
  howpublished = {arXiv:2005.04490},
  month        = may,
  year         = {2020},
}

@misc{pont_davis2017_2018,
  author       = {Jordi Pont-Tuset and others},
  title        = {The 2017 {DAVIS} Challenge on Video Object Segmentation},
  howpublished = {arXiv:1803.00557},
  month        = mar,
  year         = {2018},
}

@inproceedings{zhou_ade20k_2017,
  author    = {Bolei Zhou and Hang Zhao and Xavier Puig and Sanja Fidler and Adela Barriuso and Antonio Torralba},
  title     = {Scene Parsing through {ADE20K} Dataset},
  booktitle = {Proc. IEEE Conf. Comput. Vis. Pattern Recognit. (CVPR)},
  pages     = {5122--5130},
  month     = jul,
  year      = {2017},
  doi       = {10.1109/CVPR.2017.544},
}

@techreport{mpeg_vcm_ctc,
  author      = {{ISO/IEC JTC 1/SC 29/WG 04}},
  title       = {Common Test Conditions for Video Coding for Machines},
  institution = {ISO/IEC JTC 1/SC 29/WG 04 (MPEG Video Coding)},
  number      = {N00730},
  type        = {Output document},
  year        = {2025},
}

@techreport{mpeg_fcm_cttc,
  author      = {{ISO/IEC JTC 1/SC 29/WG 04}},
  title       = {Common Test and Training Conditions for Feature Coding for Machines},
  institution = {ISO/IEC JTC 1/SC 29/WG 04 (MPEG Video Coding)},
  number      = {N00736},
  type        = {Output document},
  year        = {2025},
}

@article{fischer2025boosting,
  author  = {Fischer, Kristian and Brand, Fabian and Kaup, Andr{\'e}},
  title   = {Boosting Neural Image Compression for Machines Using Latent Space Masking},
  journal = {IEEE Trans. Circuits Syst. Video Technol.},
  volume  = {35},
  number  = {4},
  pages   = {3719--3731},
  month   = apr,
  year    = {2025},
  doi     = {10.1109/TCSVT.2022.3195322},
}

@misc{gadot2025rl,
  author       = {Gadot, Uri and Shocher, Assaf and Mannor, Shie and Chechik, Gal and Hallak, Assaf},
  title        = {{RL-RC-DoT}: A Block-level {RL} Agent for Task-Aware Video Compression},
  howpublished = {arXiv:2501.12216},
  month        = jan,
  year         = {2025},
}

@misc{gao2025cross,
  author       = {Gao, Changsheng and Liu, Shan and Wu, Feng and Lin, Weisi},
  title        = {Cross-Architecture Universal Feature Coding via Distribution Alignment},
  howpublished = {arXiv:2506.12737},
  month        = jun,
  year         = {2025},
}

@misc{zheng2026learned,
  author       = {Zheng, Kaixiang and Salamah, Ahmed H. and Chen, Siyu and Yang, En-Hui},
  title        = {Learned {JPEG} Compression for {DNN} Vision},
  howpublished = {arXiv:2606.16185},
  month        = jun,
  year         = {2026},
}

@misc{wang2025image,
  author       = {Wang, Xiaoqi and Zhang, Yun and Lin, Weisi},
  title        = {Image Quality Assessment for Machines: Paradigm, Large-scale Database, and Models},
  howpublished = {arXiv:2508.19850},
  month        = aug,
  year         = {2025},
}

@article{oquab2024dinov2,
  author  = {Oquab, Maxime and others},
  title   = {{DINOv2}: Learning Robust Visual Features without Supervision},
  journal = {Trans. Mach. Learn. Res.},
  pages   = {1--31},
  month   = jan,
  year    = {2024},
  doi     = {10.48550/arXiv.2304.07193},
}

@misc{mmseg2020,
  author       = {{MMSegmentation Contributors}},
  title        = {{MMSegmentation}: {OpenMMLab} Semantic Segmentation Toolbox and Benchmark},
  howpublished = {\url{https://github.com/open-mmlab/mmsegmentation}},
  year         = {2020},
}

@misc{vtm239,
  author       = {{Joint Video Experts Team (JVET)}},
  title        = {{VVC} Test Model ({VTM}) Reference Software, Version 23.9},
  howpublished = {\url{https://vcgit.hhi.fraunhofer.de/jvet/VVCSoftware_VTM}},
}

@misc{bpg098,
  author       = {Bellard, Fabrice},
  title        = {{BPG} Image Format (libbpg 0.9.8)},
  howpublished = {\url{https://bellard.org/bpg/}},
}

@inproceedings{wsd,
  author    = {Hu, Shengding and others},
  title     = {{MiniCPM}: Unveiling the Potential of Small Language Models with Scalable Training Strategies},
  booktitle = {Proc. Conf. Lang. Model. (COLM)},
  year      = {2024},
}

\end{document}